\documentclass[12pt]{article}
 
\usepackage[authoryear,round]{natbib}
\usepackage{amsmath,amsthm,amssymb}
\usepackage{color}
\usepackage{graphicx,subfigure,float}
\usepackage{enumitem}
\usepackage[round]{natbib}
\usepackage{geometry}
\usepackage{multirow}
\usepackage{booktabs}
\usepackage{xr}

\def\argmin{\mathop{\rm argmin}\limits}
\newcommand{\mI}{\mathcal{I}}

\newcommand{\ind}{\perp\!\!\!\!\perp} 

\newcommand{\mbX}{\boldsymbol{X}}
\newcommand{\mbx}{\boldsymbol{x}}
\newcommand{\mbZ}{\boldsymbol{Z}}
\newcommand{\mbz}{\boldsymbol{z}}
\newcommand{\mbu}{\boldsymbol{u}}

\newcommand{\suit}[1]{\left( #1\right)}

\newcommand{\set}[1]{\left\{ #1\right\}}

\newcommand{\abs}[1]{\left| #1\right|}

\newcommand{\PiX}{\Pi(\mbX)}
\newcommand{\PiXi}{\Pi(\mbX_i)}

\newcommand{\hatPiXi}{\widehat{\Pi}(\mbX_i)}

\theoremstyle{plain}
\newtheorem{theorem}{Theorem}
\newtheorem{corollary}{Corollary}

\theoremstyle{remark}
\newtheorem{remark}{Remark}

\newtheorem{assump}{Assumption}

\usepackage[normalem]{ulem}
\begin{document}
%% Title information
%\title{Estimation of Extreme Conditional Quantile Treatment Effects}
%\maketitle

	\title{Estimation of Extreme Conditional Quantile Treatment Effects}
\author{
	Yifan Wang\textsuperscript{1},
	Jingyu Ji\textsuperscript{2},
	Liujun Chen\textsuperscript{1}
	\\[0.4cm]
	\small\textit{\textsuperscript{1}School of Management, 
		University of Science and Technology of China}
	\\
	\small\textit{\textsuperscript{2}School of Statistics and Data Science, 
		Capital University of Economics and Business}
}
\date{}
	\maketitle

\renewcommand{\thefootnote}{} % 去掉脚注编号
\footnotetext{\raggedright  Corresponding authors: Jingyu Ji (jingyuji@cueb.edu.cn); Liujun Chen (ljchen22@ustc.edu.cn).} % 添加脚注内容
\renewcommand{\thefootnote}{\arabic{footnote}} % 恢复正常脚注编号

\begin{abstract}

This paper studies extreme conditional quantile treatment effects (ECQTEs), which describe how treatment effects in the upper tail vary with observed characteristics. Under unconfoundedness and heavy tail conditions, we estimate intermediate conditional quantiles by combining inverse propensity weighting with kernel localization, then extrapolate them to extreme levels. We develop two extrapolation procedures: one estimates the extreme value index from local intermediate conditional quantiles, while the other uses a causal Hill estimator based on the marginal tails of the potential outcomes. We derive limiting distributions for the intermediate conditional quantile estimators and the resulting ECQTE estimators, and compare the procedures' variance and second order restrictions. In the simulation designs, both extrapolation estimators have lower relative mean squared error than direct estimation at the more extreme target level. In an application to college education and wages using NLSY79 data, the estimated ECQTE is positive across the examined ninth grade GPA range and increases at higher GPA percentiles.

\end{abstract}


\section{Introduction}

Many empirical questions concern how treatments affect rare but consequential outcomes. Examples include the effects of education on exceptionally high earnings \citep{brand2010benefits,heckman2018returns,cheng2021heterogeneous}, medical interventions on extreme health outcomes \citep{zhang2012causal}, and public policies on the distributions of earnings and income \citep{bitler2006mean}. These effects may vary both across the outcome distribution and with individual characteristics. In the education example, college attendance may affect the upper tail of wages differently for people with different family backgrounds or prior academic achievement. Average treatment effects do not isolate effects in the tail, and unconditional tail effects may conceal systematic heterogeneity across individuals. The extreme conditional quantile treatment effect studied in this paper captures these two dimensions of treatment effect heterogeneity.

Let $D\in\{0,1\}$ denote a binary treatment, $Y^{(1)}$ and $Y^{(0)}$ the potential outcomes under treatment and control, and $\mbX\in\mathbb{R}^{\ell}$ a vector of observed covariates. The observed outcome is $Y=DY^{(1)}+(1-D)Y^{(0)}$. Let \(\mbZ=s(\mbX)\in\mathbb{R}^r\) be a prespecified measurable function of \(\mbX\). We are interested in how the treatment effect varies with $\mbZ$.
For a given value $\mbz_0$, define the conditional quantile treatment effect as
\[
\delta(\tau| \mbz_0)=q_1(\tau| \mbz_0)-q_0(\tau| \mbz_0),
\]
where $q_j(\tau| \mbz_0)$ is the $\tau$ quantile of $Y^{(j)}$ conditional on $\mbZ=\mbz_0$, for $j=0,1$. This parameter measures the treatment effect at the \(\tau\)-th conditional quantile for individuals with \(\mbZ=\mbz_0\).

We focus on quantile levels so close to one that the sample provides little direct information about them. In a sample of size $n$, only about $n(1-\tau)$ observations are expected to exceed the $\tau$ quantile. This number remains bounded when $1-\tau$ is of order $1/n$, and the target may lie beyond the observed range when $1-\tau<1/n$. The difficulty is especially pronounced in modest samples, where the number of observations in the relevant tail can be very small. We therefore consider a sequence $\tau_n^\prime\to1$ satisfying $n(1-\tau_n^\prime)=O(1)$ and define
\[
\delta(\tau_n^\prime| \mbz_0)=q_1(\tau_n^\prime| \mbz_0)-q_0(\tau_n^\prime| \mbz_0)
\]
as the extreme conditional quantile treatment effect (ECQTE).

The ECQTE connects two dimensions of treatment effect heterogeneity that have largely been studied separately. The literature on quantile treatment effects examines distributional effects beyond the mean, beginning with the foundational work of \citet{doksum1974empirical} and \citet{koenker1978regression}. Subsequent studies developed causal quantile methods under various identifying conditions; examples include \citet{abadie2002instrumental}, \citet{chernozhukov2005iv}, and \citet{firpo2007efficient}. Methods for conditional treatment effects further allow effects to vary with observed characteristics. \citet{abrevaya2015estimating} study conditional average treatment effects, while \citet{zhou2022role} examine conditional quantile treatment effects and the role of the propensity score structure in estimation. This literature, however, typically considers fixed quantile indices bounded away from the endpoints of the distribution. Its methods are therefore not designed for target quantiles that move into the far tail as the sample size grows.

A separate literature uses extreme value theory to estimate very high quantiles that direct sample quantiles cannot estimate reliably. \citet{chernozhukov2005extremal} develops asymptotic theory for extremal quantile regression, while \citet{wang2012estimation} proposes extrapolating from intermediate to high conditional quantiles under heavy tailed distributions. In causal settings, \citet{zhang2018extremal} studies extremal quantile treatment effects under different tail regimes. More recently, \citet{deuber2023estimation} combines inverse propensity weighting, extreme value index estimation, and extreme value extrapolation to estimate extremal quantile treatment effects for heavy tailed potential outcomes. These causal extremal methods primarily define treatment effects through the marginal distributions of the potential outcomes. They therefore do not describe how an extremal treatment effect varies with a conditioning variable of substantive interest.

Neither literature directly addresses extremal treatment effect heterogeneity conditional on observed characteristics in our setting. Conditioning on $\mbZ=\mbz_0$ requires localization around $\mbz_0$ and thus reduces the effective sample size. An extreme target quantile, meanwhile, is informed by only a vanishing fraction of the observations. In observational studies, estimation must also account for nonrandom treatment assignment using the full covariate vector $\mbX$. Estimating the ECQTE therefore requires handling confounding, localization, and tail sparsity together. These features make direct local quantile estimation unstable at an extreme level because few, if any, localized observations may lie near the target quantile.

We address this problem through extrapolation. Under unconfoundedness and common support, inverse propensity weighting identifies the potential outcome distributions conditional on $\mbZ=\mbz_0$. We first estimate the treated and untreated conditional quantiles at an intermediate level $\tau_n\to1$ such that $k=n(1-\tau_n)\to\infty$. The estimator combines inverse propensity weights based on the full covariate vector $\mbX$ with kernel weights that localize observations around $\mbZ=\mbz_0$. We then extrapolate these intermediate conditional quantiles to the extreme target level $\tau_n^\prime$ and take their difference to estimate the ECQTE. This approach uses information from the intermediate tail instead of relying only on the few observations beyond the extreme target quantile.

This paper makes three contributions. First, we introduce the ECQTE as a causal measure of treatment effect heterogeneity in the extreme tail at a given value of a conditioning variable. The estimand links the conditional QTE and extremal QTE literatures and can reveal systematic variation across subpopulations that an unconditional tail effect may obscure. Second, we propose estimators that combine inverse propensity weighting, kernel localization, and extreme value extrapolation. The estimators adjust for confounding using the full set of observed covariates while allowing the tail effect to vary with a prespecified conditioning variable. Third, we establish asymptotic theory for the intermediate conditional quantile estimators and the resulting ECQTE estimators. We derive asymptotic linear representations and limiting distributions for the local intermediate estimators and characterize how extreme value index estimation affects the asymptotic behavior of the extrapolated extreme quantiles and their treatment effect contrast.

The remainder of the paper is organized as follows. Section 2 presents identification, estimation, and asymptotic theory for the ECQTE. Section 3 reports the Monte Carlo study. Section 4 presents the empirical application to college education and wages. The supplement contains proofs and supplementary results.

\section{Methodology}

Let \(\{(Y_i,D_i,\mbX_i)\}_{i=1}^n\) be an i.i.d.\ sample, let
\(\mbZ_i\) be the designated \(r\)-dimensional measurable function of \(\mbX_i\), and
fix an interior point \(\mbz_0\) of the support of \(\mbZ\).  For
\(j\in\{0,1\}\), write
\[
F_j(y|\mbx)=P(Y^{(j)}\le y|\mbX=\mbx),\qquad
F_j(y|\mbz)=P(Y^{(j)}\le y|\mbZ=\mbz),
\]
and let \(\widetilde F_j(y)=P(Y^{(j)}\le y)\) be the marginal distribution. %Throughout the paper, we assume that $F_j(y|\mbx)$ and $ F_j(y)=P(Y^{(j)}\le y)$ are continuous.
Throughout the paper, we assume that, for \(j\in\{0,1\}\), the conditional distribution function \(F_j(y | \mathbf z)\) and the marginal distribution function \(\widetilde F_j(y)\) are continuous and strictly increasing in \(y\) in their respective upper tail regions.
We use \(q_j(\tau|\mbz)\) and
\(\widetilde q_j(\tau)=\inf\{y:\widetilde F_j(y)\ge\tau\}\) for the
corresponding conditional and marginal quantiles. The upper tail conditions below imply that these conditional and marginal quantiles are positive for all sufficiently large \(\tau\). We impose the following assumptions to identify the conditional potential outcome distributions from observational data.

Let $\Pi(\mbx)=P(D=1|\mbX=\mbx)$ denote the propensity score, and let $\rho_\tau(u)=u\{\tau-\mI(u<0)\}$ denote the quantile loss function.

\begin{assump}\label{Assump:unconfoundness}
	\mbox{}
	\begin{enumerate}
		\item (Unconfoundness) $(Y^{(1)},Y^{(0)})\ind D|\mbX$. 
		\item (Common support) There exists $c>0$ such that $c<\Pi(\mbx)<1-c$ for all $\mbx\in\mathcal X$, where $\mathcal X$ is the support of $\mbX$. 
	\end{enumerate}
\end{assump}

Under Assumption~\ref{Assump:unconfoundness}, inverse probability weighting recovers the conditional distributions of the potential outcomes. Consequently, the conditional quantiles \(q_j(\tau|\mbz_0)\), \(j=0,1\), are identified by the centered population criteria
\begin{equation*}
	\begin{aligned}
		q_{0}(\tau|\mbz_0) =& \argmin_{q} \mathbb{E}\set{ \frac{1-D}{1-\PiX}\left[\rho_{\tau}\suit{Y-q}-\rho_{\tau}(Y)\right]|\mbZ =\mbz_0},\\
		q_{1}(\tau|\mbz_0) =& \argmin_{q} \mathbb{E}\set{ \frac{D}{\PiX}\left[\rho_{\tau}\suit{Y-q}-\rho_{\tau}(Y)\right]|\mbZ =\mbz_0}.
	\end{aligned}
\end{equation*}
The centered criteria are well defined without moment restrictions on \(Y\), since \(\lvert\rho_\tau(Y-q)-\rho_\tau(Y)\rvert\leq |q|\) and the inverse probability weights have conditional expectation one given \(\mbZ =\mbz_0\).

The preceding identification formulas express the conditional quantiles in terms of the observed data, but they do not resolve the difficulty of estimating those quantiles near the upper endpoint. At such levels, few observations lie in the relevant tail, and localization around $\mbz_0$ reduces the effective number further. We therefore impose regularity and tail conditions on the conditional and marginal distributions of the potential outcomes to support estimation at an intermediate level and extrapolation to the extreme target level.

\begin{assump}\label{Assump:distribution}\mbox{}
	\begin{enumerate}
		\item The support $\mathcal X$ of $\mbX$ is compact. The density $f_{\mbZ}(\mbz)$ is bounded away from zero and infinity and has bounded continuous derivatives on the support of $\mbZ$.
		\item There exist positive regularly varying functions $A_j$ with negative indices, $j=0,1$, with $\lim_{t\to\infty} A_j(t) = 0$, and positive continuous functions $g_j$ on $\mathcal{X}$ with $\mathbb{E}\suit{g_j(\mbX)}=1$ such that, as $t\to\infty$,
		\begin{equation*}
			\sup_{\mbx \in  \mathcal{X}}\abs{ \frac{1-F_j(t|\mbx)}{1-\widetilde{F}_j(t)} -g_j(\mbx)} = O\set{A_j\suit{\frac{1}{1-\widetilde{F}_j(t)}}}, \quad j=0,1.
		\end{equation*}
		\item For $j=0,1$, there exist constants $\gamma_j>0$ and $\rho_j<0$, and positive, eventually decreasing functions $\widetilde{A}_j$ satisfying $\lim_{t\to\infty}\widetilde{A}_j(t)=0$, such that
		\begin{equation*}
			\lim_{t\to\infty} \frac{1}{\widetilde{A}_j\set{1/\suit{1-\widetilde{F}_j(t)}}}\set{\frac{1-\widetilde{F}_j(tx)}{1-\widetilde{F}_j(t)}-x^{-1/\gamma_j}} = x^{-1/\gamma_j} \frac{x^{\rho_j/\gamma_j}-1}{\gamma_j\rho_j}.
		\end{equation*}
		\item Let $\widetilde{g}_j(\mbz) = \mathbb{E}\{g_j(\mbX)|\mbZ=\mbz\}$, $j=0,1$. The functions $\widetilde{g}_j$, $j=0,1$, are twice continuously differentiable with bounded second derivatives on the support of $\mbZ$.
	\end{enumerate}  
\end{assump}

Assumption~\ref{Assump:distribution}.1 imposes smoothness conditions on the density of the conditioning variables required for kernel localization. Assumption~\ref{Assump:distribution}.2 specifies a heteroscedastic extremes structure: the conditional tail magnitude varies with the covariates through \(g_j(\mbx)\), but the extreme value index is common within each treatment state \citep{einmahl2016statistics,xu2022prediction,chen2026generalized}. Assumption~\ref{Assump:distribution}.3 is a standard second order regular variation condition for heavy tailed distributions; see, for example, \citet{de2006extreme}. Assumption~\ref{Assump:distribution}.4 requires the induced tail equivalence functions to vary smoothly with the conditioning variables.

\begin{remark}
	Assumption~\ref{Assump:distribution}.2 imposes tail equivalence conditional on the full covariate vector \(X\). This condition is stronger than what is required for the conditional quantile extrapolation itself, for which a corresponding tail equivalence condition given \(\mbZ\) would suffice. The stronger formulation is convenient because it also directly controls the inverse probability weighted tail moments appearing in the asymptotic variance.
\end{remark}

Our goal is to estimate the extreme CQTE $\delta(\tau_n^\prime|\mbz_0)$, where $\tau_n^\prime$ is an extreme level, that is, $\tau_n^\prime \to 1$ and $n(1-\tau_n^\prime) =O(1)$ as $n\to\infty$.  We adopt a two step procedure.  First, we
estimate the CQTE $\delta(\tau_n|\mbz_0)$ at an intermediate quantile level
satisfying $\tau_n\to1$ and $n(1-\tau_n)\to\infty$. We then use extreme
value theory to extrapolate the intermediate quantile estimators to the
extreme level $\tau_n^\prime$.

\subsection{Intermediate CQTE Estimation}

At the intermediate level, we define the sample estimators
$\widehat q_1(\tau_n|\mbz_0)$ and
$\widehat q_0(\tau_n|\mbz_0)$ as

\begin{equation}\label{eq:intermediate_quantile_estimator}
	\begin{aligned}
		\widehat{q}_{1}(\tau_n|\mbz_0) 
		=& \argmin_{q} \frac{1}{n}\sum_{i=1}^n 
		K\suit{\frac{\mbZ_i-\mbz_0}{h}}
		\frac{D_i}{\widehat{\Pi}(\mbX_i)}
		\rho_{\tau_n}(Y_i-q),\\
		\widehat{q}_{0}(\tau_n|\mbz_0) 
		=& \argmin_{q} \frac{1}{n}\sum_{i=1}^n 
		K\suit{\frac{\mbZ_i-\mbz_0}{h}}
		\frac{1-D_i}{1-\widehat{\Pi}(\mbX_i)}
		\rho_{\tau_n}(Y_i-q).
	\end{aligned}
\end{equation}
Here, $K(\cdot)$ is a kernel function and $h$ is a bandwidth. The corresponding CQTE estimator is
\begin{equation*}
	\widehat{\delta}(\tau_n|\mbz_0) = \widehat{q}_{1}(\tau_n|\mbz_0)- \widehat{q}_{0}(\tau_n|\mbz_0).
\end{equation*}

Here, $\widehat\Pi(\cdot)$ denotes an estimator of the propensity score.
Propensity score estimation is well studied; examples include the
nonparametric sieve methods of \citet{hirano2003efficient} and
\citet{firpo2007efficient}, and the semiparametric methods of
\citet{zhou2022role}. We impose the following uniform convergence
condition.

\begin{assump}\label{Assump:propensity}
	For some $\alpha>0$, as $n\to\infty$, $\sup_{\mbx \in \mathcal{X}}\abs{\widehat{\Pi}(\mbx)-\Pi(\mbx)}=O_P(n^{-\alpha})$.
\end{assump}

\begin{assump}\label{Assump:Kernel}
	The kernel function \(K:\mathbb R^r\to[0,\infty)\) is a bounded,
	symmetric density satisfying
	\(\int \mbu\mbu^\top K(\mbu)d\mbu<\infty\) componentwise and
	\(\int K^2(\mbu)d\mbu=:\|K\|^2<\infty\).
\end{assump}

\begin{assump}\label{Assump:k:choice}
	Denote $k=n(1-\tau_n)$. As $n\to\infty$,
	$k\to\infty$, $k/n\to0$, $kh^r\to\infty$,
	$kh^{r+4}\to0$, and $kh^r=o(n^{2\alpha})$. In addition,
	\[
	\sqrt{kh^r}
	\left\{|A_j(n/k)|+|\widetilde A_j(n/k)|\right\}
	=o(1),\qquad j=0,1.
	\]
\end{assump}

Assumption~\ref{Assump:Kernel} imposes standard conditions satisfied by commonly used kernels, such as the Epanechnikov kernel.
Section~\ref{sec:comparison} provides polynomial rate examples showing that the conditions in Assumption~\ref{Assump:k:choice} can hold jointly.

We first derive a joint asymptotic representation for the two intermediate conditional quantile estimators, which underlies the asymptotic analysis of the intermediate CQTE estimator and its extrapolated extreme counterpart

For $j=0,1$, define the propensity weighted tail factors
\begin{equation*}
	\ell_0(\mbz)=\mathbb{E}\!\left[\frac{g_0(\mbX)}{1-\Pi(\mbX)}\,|\,\mbZ=\mbz\right],
	\qquad
	\ell_1(\mbz)=\mathbb{E}\!\left[\frac{g_1(\mbX)}{\Pi(\mbX)}\,|\,\mbZ=\mbz\right].
\end{equation*}

\begin{theorem}\label{theorem:Intermediate}
	Suppose that Assumptions~\ref{Assump:unconfoundness}--\ref{Assump:k:choice} hold and that $\ell_j$ is continuous at $\mbz_0$ for $j=0,1$. Then, as $n\to\infty$,
	\begin{equation*}
		\begin{aligned}
			\sqrt{kh^{r}}\suit{\frac{\widehat{q}_{1}(\tau_n|\mbz_0)}{q_{1}(\tau_n|\mbz_0)}-1} = &-\frac{\gamma_1 }{f_{\mbZ}(\mbz_0)} \frac{1}{\sqrt{kh^r}}\sum_{i=1}^n \frac{D_i}{\PiXi} \set{\mI\suit{Y_i\le q_{1}(\tau_n|\mbz_0) }-\tau_n}K_i+o_P(1),\\
			\sqrt{kh^{r}}\suit{\frac{\widehat{q}_{0}(\tau_n|\mbz_0)}{q_{0}(\tau_n|\mbz_0)}-1} = &-\frac{\gamma_0 }{f_{\mbZ}(\mbz_0)} \frac{1}{\sqrt{kh^r}}\sum_{i=1}^n \frac{1-D_i}{1-\PiXi} \set{\mI\suit{Y_i\le q_{0}(\tau_n|\mbz_0) }-\tau_n}K_i+o_P(1),
		\end{aligned}
	\end{equation*}
	where \(K_i=K\{(\mbZ_i-\mbz_0)/h\}\). Moreover, as $n\to\infty$,
	\begin{equation*}
		\set{ \sqrt{kh^{r}}\suit{\frac{\widehat{q}_{1}(\tau_n|\mbz_0)}{q_{1}(\tau_n|\mbz_0)}-1} , \sqrt{kh^{r}}\suit{\frac{\widehat{q}_{0}(\tau_n|\mbz_0)}{q_{0}(\tau_n|\mbz_0)}-1} }^\top \stackrel{d}{\to} N\suit{\boldsymbol{0}, \boldsymbol{\Sigma}},
	\end{equation*}
	with 
	\begin{equation*}
		\boldsymbol{\Sigma} = \left[ 
		\begin{array}{cc}
			\|K\|^2 \frac{\gamma_1^2\ell_1(\mbz_0)}{f_{\mbZ}(\mbz_0)\widetilde{g}_1(\mbz_0)} & 0 \\
			0 &  \|K\|^2 \frac{\gamma_0^2\ell_0(\mbz_0)}{f_{\mbZ}(\mbz_0)\widetilde{g}_0(\mbz_0)}
		\end{array}
		\right].
	\end{equation*}
	
\end{theorem}

To derive a nondegenerate limiting distribution for the difference between the treated and untreated conditional quantiles, we must account for their potentially different tail magnitudes. The following condition characterizes their relative order in the upper tail.

\begin{assump}\label{Assump:qte:ratio}
	As $\tau \to 1$, 
	$
	q_1(\tau|\mbz_0)/ q_0(\tau|\mbz_0) \to \kappa \in [0,\infty].
	$
	%    For the endpoint cases we use the conventions   \(1/0=\infty\), \(1/\infty=0\), and    \(\min(1,\infty)=1\).
\end{assump}

For the endpoint cases, we use the conventions $1/0=\infty$, $1/\infty=0$, and $\min(1,\infty)=1$.
The endpoint cases $\kappa=0$ and $\kappa=\infty$ allow for substantially
different upper tail magnitudes across the two potential outcome
distributions, while $0<\kappa<\infty$ corresponds to comparable tail
magnitudes.

Denote 
\begin{equation*}
	\beta_{\tau_n} = \frac{\sqrt{kh^r}}{\max(q_1(\tau_n|\mbz_0), q_0(\tau_n|\mbz_0))},
\end{equation*}
and
\begin{equation*}
	\begin{aligned}
		V_\kappa(\mbz_0)
		:=\frac{\|K\|^2}{f_{\mbZ}(\mbz_0)}
		\Bigg\{&
		\min(1,\kappa)^2
		\frac{\gamma_1^2\ell_1(\mbz_0)}{\widetilde g_1(\mbz_0)}
		{}+
		\min(1,1/\kappa)^2
		\frac{\gamma_0^2\ell_0(\mbz_0)}{\widetilde g_0(\mbz_0)}
		\Bigg\}.
	\end{aligned}
\end{equation*}
Theorem~\ref{theorem:Intermediate} and Assumption~\ref{Assump:qte:ratio} yield the limiting distribution of the intermediate CQTE estimator.

\begin{corollary}\label{theorem:corollary:qte:intermediate}
	Assume the same conditions as in Theorem~\ref{theorem:Intermediate}. Moreover, suppose that Assumption~\ref{Assump:qte:ratio} holds. Then, as $n\to\infty$,
	\begin{equation*}
		\beta_{\tau_n}\suit{ \widehat{\delta}(\tau_n|\mbz_0) - \delta(\tau_n|\mbz_0)}
		\stackrel{d}{\to} N\{0,V_\kappa(\mbz_0)\}.
	\end{equation*}
\end{corollary}

Corollary~\ref{theorem:corollary:qte:intermediate} gives the limiting distribution of the CQTE estimator at an intermediate quantile level. Direct local estimation, however, is generally infeasible at an extreme level.

To estimate the ECQTE at the extreme target level, we extrapolate the intermediate conditional quantile estimators using extreme value approximations. Let
\begin{equation*}
	d_n=\frac{1-\tau_n}{1-\tau_n^\prime}.
\end{equation*}

Under the heavy tail conditions in Assumption~\ref{Assump:distribution}, the conditional quantiles satisfy
\begin{equation*}
	\frac{q_j(\tau_n^\prime|\mbz_0)}
	{q_j(\tau_n|\mbz_0)}
	\sim d_n^{\gamma_j},
	\qquad j=0,1.
\end{equation*}

We consider two extrapolation procedures that differ in how they estimate the extreme value indices. The first uses a generalized Hill estimator constructed from several local intermediate conditional quantiles, whereas the second uses a causal Hill estimator based on marginal tail observations. Sections~\ref{sec:GH} and~\ref{sec:CH} develop these procedures, respectively. We use the superscripts \(\mathrm{GH}\) and \(\mathrm H\) to distinguish the corresponding estimators.  
\subsection{Extreme CQTE Estimation Using the Generalized Hill Estimator}\label{sec:GH}

We first construct a generalized Hill estimator from several local intermediate conditional quantiles. This approach uses tail information localized at the conditioning value \(z_0\) and follows directly from the local structure of the intermediate conditional quantile estimator.

%Following \citet{he2022extremal}, let $l_m=0.75^m$ ($m=1,\ldots,J$) for a fixed integer $J\ge1$. We define the intermediate quantile levels as follows:
%\begin{equation}
%    \tau_{n,m} = 1-l_m(1-\tau_n), \quad m=1,\ldots,J,
%\end{equation}
%together with weights $\phi_m=l_m^{0.5}$. The generalized Hill estimator of the extreme value index is defined as
%\begin{equation*}

%Following \citet{he2022extremal}, we set \(J=10\).

Following \citet{he2022extremal}, fix an integer \(J\geq 1\) and let
\(l_m=0.75^m\), \(m=1,\ldots,J\). Define the intermediate quantile
levels by
\begin{equation*}
	\tau_{n,m}=1-l_m(1-\tau_n),
	\qquad m=1,\ldots,J.
\end{equation*}
Associate with each level \(\tau_{n,m}\) the weight
\(\phi_m=l_m^{0.5}\). The generalized Hill estimator of the extreme
value index is defined as
\begin{equation*}
	\widetilde{\gamma}_j
	:=
	\frac{
		\sum_{m=1}^{J}\phi_m
		\log\left[
		\widehat q_j(\tau_{n,m}|\mbz_0)/
		\widehat q_j(\tau_n|\mbz_0)
		\right]
	}{
		\sum_{m=1}^{J}\phi_m\log(1/l_m)
	},
	\qquad j=0,1.
\end{equation*}

Following \citet{he2022extremal}, we set \(J=10\). The following theorem establishes the joint asymptotic distribution of the generalized Hill estimators.
\begin{theorem}\label{theorem:GH:normality}
	Suppose the conditions of Theorem~\ref{theorem:Intermediate} hold.
	Then, as \(n\to\infty\),
	\begin{equation}\label{eq:GH:joint:CLT}
		\sqrt{kh^r}
		\begin{pmatrix}
			\widetilde{\gamma}_1-\gamma_1\\
			\widetilde{\gamma}_0-\gamma_0
		\end{pmatrix}
		\stackrel{d}{\longrightarrow}
		N\!\left[
		\begin{pmatrix}0\\0\end{pmatrix},
		D_J
		\begin{pmatrix}\sigma_1^2&0\\0&\sigma_0^2\end{pmatrix}
		\right].
	\end{equation}
	In particular, for \(j=0,1\),
	\begin{equation*}
		\sqrt{kh^r}\bigl(\widetilde{\gamma}_j-\gamma_j\bigr)
		\stackrel{d}{\longrightarrow} N\!\left(0,\,D_J\sigma_j^2\right),
	\end{equation*}
	where
	\begin{equation*}
		\sigma_j^2
		= \frac{\|K\|^2\gamma_j^2\,\ell_j(\mbz_0)}
		{f_{\mbZ}(\mbz_0)\,\widetilde{g}_j(\mbz_0)}, \quad
		D_J
		=
		\frac{
			\displaystyle
			\sum_{m=1}^{J}l_m^{-0.5}
			\left(
			2\sum_{m^\prime=m+1}^{J}l_{m^\prime}^{0.5}
			+l_m^{0.5}
			\right)
			-
			\left(\sum_{m=1}^{J}l_m^{0.5}\right)^2
		}{
			\displaystyle
			\left\{
			\sum_{m=1}^{J}l_m^{0.5}\log(1/l_m)
			\right\}^2
		}.
	\end{equation*}
\end{theorem}

We next use $\widetilde{\gamma}_j$ to extrapolate the intermediate
conditional quantile to the extreme level:
\begin{equation*}
	\widehat q_j^{\mathrm{GH}}(\tau_n^\prime|\mbz_0)
	:=\widehat q_j(\tau_n|\mbz_0)d_n^{\widetilde{\gamma}_j},
	\qquad j=0,1.
\end{equation*}
The following theorem gives its asymptotic behavior.

\begin{theorem}\label{theorem:GH:extreme}
	
	Suppose the conditions of Theorem~\ref{theorem:Intermediate} hold,
	and $d_n\to\infty$, $(\log d_n)^2 = o(kh^r)$.
	Then, as $n\to\infty$, for $j=0,1$,
	\begin{equation}\label{eq:GH:extreme:stmt}
		\frac{\sqrt{kh^r}}{\log d_n}
		\left(
		\frac{ \widehat{q}_j^{\mathrm{GH}}(\tau_n^\prime|\mbz_0)}
		{q_j(\tau_n^\prime|\mbz_0)}-1
		\right)
		=
		\sqrt{kh^r}\bigl(\widetilde{\gamma}_j-\gamma_j\bigr)
		+o_P(1).
	\end{equation}
\end{theorem}

Define
\begin{equation*}
	\widehat\delta_{\mathrm{GH}}(\tau_n^\prime|\mbz_0)
	:=\widehat q_1^{\mathrm{GH}}(\tau_n^\prime|\mbz_0)
	-\widehat q_0^{\mathrm{GH}}(\tau_n^\prime|\mbz_0).
\end{equation*}

For the extreme CQTE, define the normalization
\begin{equation*}
	\beta_{\tau_n^\prime}^{\mathrm{GH}}
	=
	\frac{\sqrt{kh^r}}
	{\log d_n\cdot
		\max\bigl(q_1(\tau_n^\prime|\mbz_0),\,q_0(\tau_n^\prime|\mbz_0)\bigr)}.
\end{equation*}
Theorems~\ref{theorem:GH:normality} and~\ref{theorem:GH:extreme}, together with Assumption~\ref{Assump:qte:ratio}, give the asymptotic distribution of the generalized Hill extreme CQTE estimator. 

\begin{corollary}\label{corollary:GH:extreme}
	
	Suppose the conditions of Theorem~\ref{theorem:Intermediate} and
	Assumption~\ref{Assump:qte:ratio} hold, $d_n\to\infty$,
	and $(\log d_n)^2=o(kh^r)$. Then, as $n\to\infty$,
	\begin{equation*}
		\beta_{\tau_n^\prime}^{\mathrm{GH}}
		\Bigl(
		\widehat{\delta}_{\mathrm{GH}}(\tau_n^\prime|\mbz_0)
		-\ \delta(\tau_n^\prime|\mbz_0)
		\Bigr)
		\stackrel{d}{\longrightarrow}
		N\!\left(
		0,\;
		D_J
		\left[
		\min(1,\kappa)^2\sigma_1^2
		+\min\!\left(1,\tfrac{1}{\kappa}\right)^2\sigma_0^2
		\right]
		\right).
	\end{equation*}
\end{corollary}

\subsection{Extreme CQTE Estimation Using the Causal Hill Estimator}\label{sec:CH}
Under Assumption~\ref{Assump:distribution}, the extreme value index \(\gamma_j\) does not vary with \(\mbX\) \citep{xu2022prediction}. We therefore estimate \(\gamma_j\) without localization, using the full sample and the IPW causal Hill estimator of \citet{deuber2023estimation}.
Specifically,
\begin{equation*}
	\begin{aligned}
		\widehat{\gamma}_1
		=&\frac{1}{n(1-\tau_n)}
		\sum_{i=1}^n 
		\set{\log (Y_i)-\log(\widehat{q}_1(\tau_n))}
		\frac{D_i}{\hatPiXi}
		\mI\suit{Y_i>\widehat{q}_1(\tau_n)},\\
		\widehat{\gamma}_0
		=&\frac{1}{n(1-\tau_n)}
		\sum_{i=1}^n 
		\set{\log (Y_i)-\log(\widehat{q}_0(\tau_n))}
		\frac{1-D_i}{1-\hatPiXi}
		\mI\suit{Y_i>\widehat{q}_0(\tau_n)},
	\end{aligned}
\end{equation*}
where the marginal IPW quantile estimators are
\begin{equation*}
	\begin{aligned}
		\widehat{q}_1(\tau_n)  
		=& \argmin_{q\in \mathbb{R}} 
		\sum_{i=1}^n 
		\frac{D_i}{\hatPiXi} 
		\rho_{\tau_n}(Y_i-q), \\
		\widehat{q}_0(\tau_n)  
		=& \argmin_{q\in \mathbb{R}} 
		\sum_{i=1}^n 
		\frac{1-D_i}{1-\hatPiXi} 
		\rho_{\tau_n}(Y_i-q).
	\end{aligned}
\end{equation*}

The causal Hill extrapolated conditional quantile estimators are
\begin{equation*}
	\widehat{q}_j^{\mathrm H}(\tau_n^\prime|\mbz_0)
	:=\widehat{q}_j(\tau_n|\mbz_0)d_n^{\widehat{\gamma}_j},
	\qquad j=0,1.
\end{equation*}

The accuracy of the extrapolated conditional quantiles also depends on the estimated extreme value indices. The following rate condition controls their contribution to the extrapolation error.

\begin{assump}\label{Assump:hat:gamma}
	As $n\to\infty$,  
	\begin{equation}\label{eq:hat:gamma}
		\widehat{\gamma}_j -\gamma_j = O_P(k^{-1/2}),\qquad j=0,1.
	\end{equation}
\end{assump}

\citet{deuber2023estimation} establish the rate in \eqref{eq:hat:gamma} under their regularity conditions. We establish the asymptotic expansion of $\widehat{q}_1^{\mathrm H}(\tau_n^\prime|\mbz_0)$ and $ \widehat{q}_0^{\mathrm H}(\tau_n^\prime|\mbz_0)$ in the following theorem. 

\begin{theorem}\label{theorem:extreme}
	
	Assume the same conditions as in Theorem~\ref{theorem:Intermediate}.
	Further assume that the causal Hill estimators
	\(\widehat{\gamma}_j\), \(j=0,1\), satisfy
	Assumption~\ref{Assump:hat:gamma}, and that
	\(d_n\to\infty\) and
	$
	h^{r/2}\log d_n\to0.
	$
	Then, as $n\to\infty$,
	\begin{equation*}
		\sqrt{kh^{r}}\suit{\frac{\widehat{q}_{j}^{\mathrm H}(\tau_n^\prime|\mbz_0)}{q_{j}(\tau_n^\prime|\mbz_0)}-1} =   \sqrt{kh^{r}}\suit{\frac{\widehat{q}_{j}(\tau_n|\mbz_0)}{q_{j}(\tau_n|\mbz_0)}-1} +o_P(1), \quad j=0,1.
	\end{equation*}
\end{theorem}

Define the causal Hill extrapolated CQTE estimator by
\begin{equation*}
	\widehat\delta_{\mathrm H}(\tau_n^\prime|\mbz_0)
	:=\widehat q_1^{\mathrm H}(\tau_n^\prime|\mbz_0)
	-\widehat q_0^{\mathrm H}(\tau_n^\prime|\mbz_0).
\end{equation*}

To obtain a unified normalization for the extreme CQTE, define
\begin{equation*}
	\beta_{\tau_n^\prime}^{\mathrm H} = \frac{\sqrt{kh^r}}{\max(q_1(\tau_n^\prime|\mbz_0), q_0(\tau_n^\prime|\mbz_0))}.
\end{equation*}
Theorem~\ref{theorem:extreme} and Assumption~\ref{Assump:qte:ratio} then yield the following result.

\begin{corollary}\label{theorem:corollary:qte:extreme}
	Suppose the conditions of Theorem~\ref{theorem:extreme} and
	Assumption~\ref{Assump:qte:ratio} hold. Then, as $n\to\infty$,
	\begin{equation*}
		\beta_{\tau_n^\prime}^{\mathrm H}\suit{\widehat{\delta}_{\mathrm H}(\tau_n^\prime|\mbz_0) - \delta(\tau_n^\prime|\mbz_0)}
		\stackrel{d}{\to}N\{0,V_\kappa(\mbz_0)\}.
	\end{equation*}
\end{corollary}

Corollary~\ref{theorem:corollary:qte:extreme} shows that the causal Hill based extreme CQTE estimator has the same first order variance as the intermediate CQTE estimator under the stated rate condition. The next subsection compares the two extrapolation procedures.

\subsection{Asymptotic Comparison of the Two Extrapolation Procedures}\label{sec:comparison}

The two extrapolation procedures differ in their first order stochastic errors and in the second order restrictions they impose on the intermediate order $k$. For the same sequence of $k$ satisfying the stated sufficient conditions, Corollaries~\ref{corollary:GH:extreme} and~\ref{theorem:corollary:qte:extreme} imply
\begin{equation*}
	\frac{\operatorname{AVar}_{\mathrm{GH}}}
	{\operatorname{AVar}_{\mathrm{H}}}
	=D_J(\log d_n)^2.
\end{equation*}
Since $D_J$ is fixed and positive and $d_n\to\infty$, the causal Hill procedure has the smaller first order variance for a common $k$ satisfying both sets of sufficient conditions. The generalized Hill procedure pays the additional factor $D_J(\log d_n)^2$ because its extreme value indices are estimated from local intermediate conditional quantiles.

We next compare sufficient ranges for the intermediate order under the stated conditions for the two methods. Let $h=n^{-a}$ and $k=n^\eta$, where $a>0$ and $0<\eta<1$. In this subsection, we additionally consider target levels satisfying $\log d_n=O(\log n)$, so that the logarithmic extrapolation conditions hold automatically for the polynomial sequences considered below whenever $\eta>ar$. Suppose, uniformly over $j=0,1$, that
\begin{equation*}
	|A_j(t)|=O(t^{-\beta_A}),\qquad
	|\widetilde A_j(t)|=O(t^{-\beta_M})
\end{equation*}
for some $\beta_A,\beta_M>0$. For the generalized Hill procedure, a sufficient range for $\eta$ is 
\begin{equation*}
	ar<\eta<\min\left\{1,\,a(r+4),\,ar+2\alpha,\,
	\frac{2\beta_A+ar}{2\beta_A+1},\,
	\frac{2\beta_M+ar}{2\beta_M+1}\right\}.
\end{equation*}

For the causal Hill procedure, Theorem~\ref{theorem:extreme} requires the high level rate $\widehat\gamma_j-\gamma_j=O_P(k^{-1/2})$ and $h^{r/2}\log d_n\to0$.  A convenient sufficient condition is $\sqrt{k}|\widetilde A_j(n/k)|=o(1)$, together with suitable conditions on the estimated propensity score; a finite limit of $\sqrt{k}\widetilde A_j(n/k)$ can also yield the stated rate \citep{deuber2023estimation}. Under this condition, a sufficient range for $\eta$ is  
\begin{equation*}
	ar<\eta<\min\left\{1,\,a(r+4),\,ar+2\alpha,\,
	\frac{2\beta_A+ar}{2\beta_A+1},\,
	\frac{2\beta_M}{2\beta_M+1}\right\}.
\end{equation*}

Only the last term differs between the two bounds. If the causal Hill last term is smaller than the other four bounds, it narrows the sufficient range of $\eta$ under the stated conditions; otherwise both procedures have the same upper bound.

\section{Simulation}

\subsection{Simulation Setup}

The simulation study evaluates the finite sample performance of the two proposed extrapolation estimators and compares them with direct extreme conditional quantile estimation under different tail behaviors.
For simplicity, we consider the two dimensional covariate vector \(\mbX=(Z,X_1)^\top\), where the conditioning variable \(Z\) and the covariate \(X_1\) are independently and uniformly distributed on \((0,1)\). Given \(\mbX\), the treatment variable satisfies \(D|\mbX\sim\mathrm{Bernoulli}(\Pi(\mbX))\), where the propensity score function is specified as
\[
\Pi(\mbX)
=
\frac{\exp\{(Z+X_1)/\sqrt{2}\}}
{1+\exp\{(Z+X_1)/\sqrt{2}\}}.
\]
Throughout the simulation, the propensity score is estimated by a polynomial sieve logistic regression based on \(\mbX=(Z,X_1)^\top\). The sieve basis contains all polynomial terms \(Z^aX_1^b\) with \(1\leq a+b\leq L_n\), together with an intercept, where \(L_n=\lfloor 2n^{1/11}\rfloor\). Thus, \(L_n=3\) for \(n=2000\) and \(L_n=4\) for \(n=5000\). The average propensity score under this design is \(E[\Pi(\mbX)]\approx0.67\). The propensity scores remain bounded away from zero and one, providing adequate overlap between the treated and control groups.

We consider the following three data generating models:
\begin{align*}
	\mathrm{M1}:\quad
	&Y^{(0)}=\exp(-Z-2X_1^2)\varepsilon_0,
	\qquad
	Y^{(1)}=4\exp(2Z-Z^2-X_1^2)\varepsilon_1,
	\qquad
	\varepsilon_0,\varepsilon_1\sim |t_3|,\\
	\mathrm{M2}:\quad
	&Y^{(0)}=2\exp(-2Z+2X_1)\varepsilon_0,
	\qquad
	Y^{(1)}=(3+4X_1)\exp(-Z+2X_1)\varepsilon_1,\\
	&\varepsilon_0\sim\mathrm{Fr\acute{e}chet}(2.5),
	\qquad
	\varepsilon_1\sim\mathrm{Fr\acute{e}chet}(3),\\
	\mathrm{M3}:\quad
	&Y^{(0)}=(1+2X_1)\exp(-Z-X_1)\varepsilon_0,
	\qquad
	Y^{(1)}=(4-2X_1)\varepsilon_1,\\
	&\varepsilon_0\sim\mathrm{Pareto}(3),
	\qquad
	\varepsilon_1\sim\mathrm{Pareto}(2.5).
\end{align*}
For the Fr\'echet and Pareto distributions, the parameter in parentheses denotes the tail shape parameter \(\alpha\), so that the corresponding extreme value index is \(\gamma=1/\alpha\).  

The simulation study considers two sample sizes, \(n\in\{2000,5000\}\), and two target extreme quantile levels, \(\tau_n'\in\{0.995,0.999\}\). For each setting, we use \(B=2000\) Monte Carlo replications. We use the Gaussian kernel in all local kernel weighted estimation steps. The main results in this section are based on \(n=5000\), \(z_0=0.5\), and the bandwidth \(h=n^{-0.2}\). Additional results for \(n=2000\), alternative conditioning points \(z_0\in\{0.3,0.7\}\), and the larger bandwidth \(h=n^{-0.1}\) are reported in the supplementary simulation analysis.

In addition to the generalized Hill and causal Hill extrapolation estimators introduced in the previous section, we include a direct estimator for comparison. Motivated by the propensity score based conditional quantile treatment effect estimator of \citet{zhou2022role}, the direct estimator is defined as
\[
\widehat{\delta}_{\mathrm{Direct}}(\tau_n'|z_0)
=
\widehat q_1(\tau_n'|z_0)
-
\widehat q_0(\tau_n'|z_0),
\]
where \(\widehat q_j(\tau_n'|z_0)\), \(j=0,1\), is obtained from \eqref{eq:intermediate_quantile_estimator} after replacing \(\tau_n\) by \(\tau_n'\). In the figures and discussion below, ``Hill'' refers to the causal Hill estimator \(\widehat\delta_{\mathrm H}\), and ``GH'' refers to the generalized Hill estimator \(\widehat\delta_{\mathrm{GH}}\).

We approximate the true value of \(\delta(\tau_n'|z_0)\) numerically. Given \(Z=z_0\), the remaining covariate \(X_1\) follows a uniform distribution on \((0,1)\). For each \(j\in\{0,1\}\), integrating over \(X_1\) yields the conditional distribution function of \(Y^{(j)}|Z=z_0\). We then solve numerically for the corresponding conditional quantile \(q_j(\tau_n'|z_0)\). Finally, the true ECQTE is obtained from \(\delta(\tau_n'|z_0)=q_1(\tau_n'|z_0)-q_0(\tau_n'|z_0)\).

Table~\ref{tab:true_values} reports the true conditional quantiles and ECQTE values for the three models at \(z_0\in\{0.3,0.5,0.7\}\). The true ECQTE is larger at \(\tau_n'=0.999\) than at \(\tau_n'=0.995\) in all three models, reflecting the increasing magnitude of the treatment effect in the more extreme upper tail. The conditioning point patterns differ across the designs: the true ECQTE increases with \(z_0\) in Models M1 and M3, whereas it decreases with \(z_0\) in Model M2.

\begin{table}[htbp]
	\centering
	\caption{True conditional quantiles and ECQTE values under the simulation designs.}
	\label{tab:true_values}
	\small
	\setlength{\tabcolsep}{5pt}
	\begin{tabular}{lcrrrrrr}
		\toprule
		& & \multicolumn{3}{c}{\(\tau_n'=0.995\)} & \multicolumn{3}{c}{\(\tau_n'=0.999\)} \\
		\cmidrule(lr){3-5}\cmidrule(lr){6-8}
		Model & \(z_0\) & \(q_0\) & \(q_1\) & ECQTE & \(q_0\) & \(q_1\) & ECQTE \\
		\midrule
		M1 & 0.3 & 3.89 & 39.32 & 35.43 & 6.80 & 68.41 & 61.61 \\
		M1 & 0.5 & 3.19 & 49.99 & 46.80 & 5.56 & 86.97 & 81.40 \\
		M1 & 0.7 & 2.61 & 58.66 & 56.05 & 4.56 & 102.06 & 97.50 \\
		\midrule
		M2 & 0.3 & 35.28 & 112.33 & 77.05 & 67.31 & 192.60 & 125.29 \\
		M2 & 0.5 & 23.65 & 91.97 & 68.32 & 45.12 & 157.68 & 112.57 \\
		M2 & 0.7 & 15.85 & 75.30 & 59.44 & 30.24 & 129.10 & 98.86 \\
		\midrule
		M3 & 0.3 & 5.04 & 25.66 & 20.62 & 8.61 & 48.84 & 40.22 \\
		M3 & 0.5 & 4.12 & 25.66 & 21.53 & 7.05 & 48.84 & 41.79 \\
		M3 & 0.7 & 3.38 & 25.66 & 22.28 & 5.77 & 48.84 & 43.06 \\
		\bottomrule
	\end{tabular}
\end{table}

\subsection{Simulation Results}

We first examine the relative errors of the extreme CQTE estimators. For an estimator \(\widehat{\delta}_{M}(\tau_n'|z_0)\), where \(M\in \{\mathrm{Direct},\mathrm H,\mathrm{GH}\}\), the relative error is defined as
\[
\operatorname{RelErr}(\widehat{\delta}_{M})
=
\frac{\widehat{\delta}_{M}(\tau_n'|z_0)}
{\delta(\tau_n'|z_0)}
-1.
\]

\begin{figure}[htbp]
	\centering
	\includegraphics[width=0.98\textwidth]{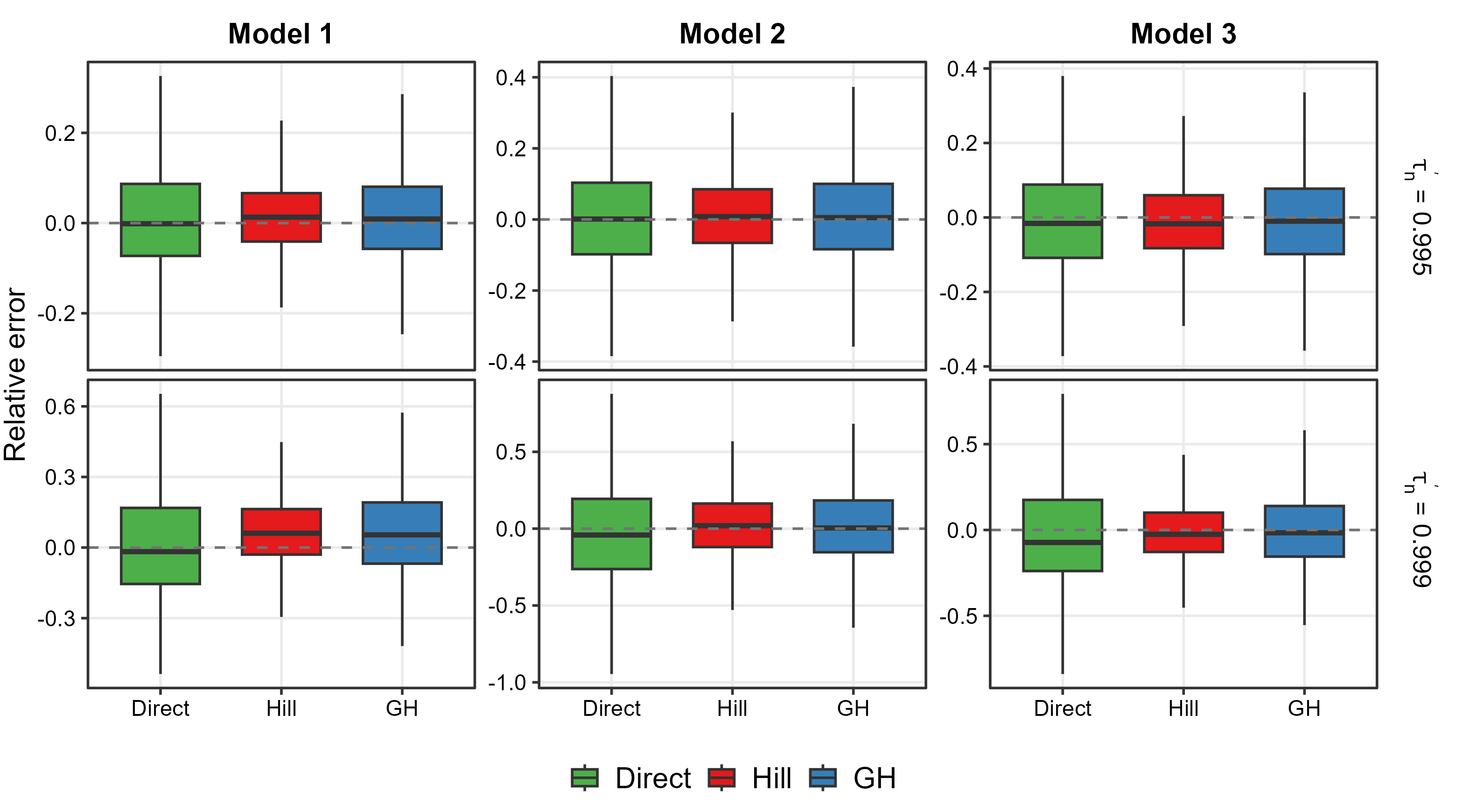}
	\caption{Relative errors of the extreme CQTE estimators for \(n=5000\), \(z_0=0.5\), \(h=n^{-0.2}\), and \(k=150\).}
	\label{fig:sim_main_boxplot}
\end{figure}

Figure~\ref{fig:sim_main_boxplot} displays the relative errors of the Direct, causal Hill, and generalized Hill estimators at \(z_0=0.5\), under the main bandwidth \(h=n^{-0.2}\), with \(n=5000\) and \(k=150\).

At \(\tau_n'=0.995\), the three methods have broadly similar finite sample behavior, and their relative errors are centered close to zero. At the more extreme level \(\tau_n'=0.999\), the distributions become more dispersed, reflecting the greater difficulty of estimating a more extreme conditional quantile. The direct estimator is especially variable in some settings, while the two extrapolation based estimators remain relatively stable. The causal Hill estimator \(\widehat\delta_{\mathrm H}\) and generalized Hill estimator \(\widehat\delta_{\mathrm{GH}}\) also have similar centers, although their dispersion differs across models and target levels.

\begin{figure}[htbp]
	\centering
	\includegraphics[width=0.98\textwidth]{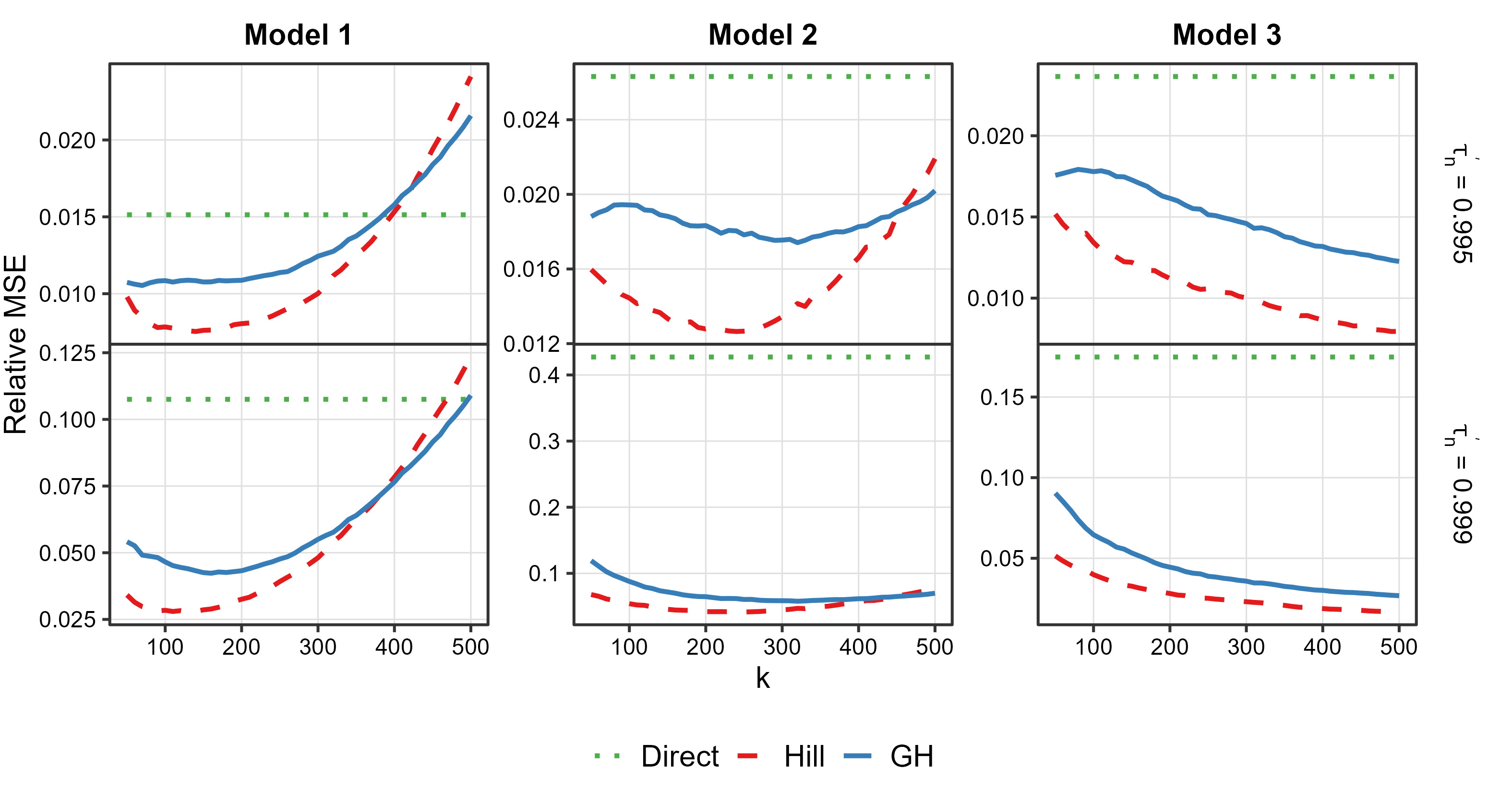}
	\caption{Relative MSE of the extreme CQTE estimators for different choices of \(k\), with \(n=5000\), \(z_0=0.5\), and \(h=n^{-0.2}\).}
	\label{fig:sim_main_mse}
\end{figure}

We next investigate the sensitivity of the estimators to the choice of \(k\). The relative mean squared error is defined as

\[
\operatorname{RelMSE}
=
\frac{1}{B}
\sum_{b=1}^B
\left(
\frac{\widehat{\delta}^{(b)}(\tau_n'|z_0)}
{\delta(\tau_n'|z_0)}
-1
\right)^2.
\]
Figure~\ref{fig:sim_main_mse} reports the relative MSE of all three estimators as functions of \(k\), for \(n=5000\), \(z_0=0.5\), and \(h=n^{-0.2}\). We consider \(k=50,60,\ldots,500\). Since the direct estimator does not depend on \(k\), its relative MSE is represented by a horizontal reference line.

The MSE curves differ clearly across the three error distributions. In the exact Pareto model M3, the relative MSEs of both extrapolation estimators decrease over the range of \(k\) considered, and the causal Hill estimator has a smaller relative MSE than the generalized Hill estimator. This behavior is consistent with the absence of second order tail approximation bias in the exact Pareto model, so increasing \(k\) mainly reduces sampling variability over the range considered.

In the absolute \(t\) model M1 and the Fr\'echet model M2, the relative MSEs decrease at first and then increase when \(k\) becomes large. This pattern reflects the bias and variance tradeoff in extreme value estimation. A small \(k\) uses fewer tail observations and may lead to greater variance, while a large \(k\) includes observations farther from the extreme tail and may increase tail approximation bias. The causal Hill estimator has a smaller MSE at small and moderate values of \(k\), whereas the generalized Hill estimator becomes competitive and eventually has a smaller MSE when \(k\) is sufficiently large. Thus, the causal Hill and generalized Hill MSE curves cross in both models. These findings illustrate that the lower first order asymptotic variance of the causal Hill estimator, as established in Section 2.4 for a common \(k\) satisfying both sets of sufficient conditions, does not necessarily translate into a smaller finite sample MSE, particularly when tail approximation bias becomes more important at larger values of \(k\).

The gain from extrapolation is clearest at \(\tau_n'=0.999\): throughout the relevant range of \(k\), both extrapolation estimators have lower relative MSE than the direct estimator in all three models. At \(\tau_n'=0.995\), the differences are smaller, and using too large an intermediate order can erase the gain. Thus the simulations favor extrapolation for the more extreme target, but they also show that the choice of \(k\) matters.

The supplementary simulation analysis reports the variance and squared bias components of the MSE, along with results for \(n=2000\), \(z_0\in\{0.3,0.7\}\), and \(h=n^{-0.1}\).

\section{Real Data Application}

We examine how the extreme conditional quantile treatment effect of college education varies with ninth grade academic performance using wage data from the National Longitudinal Survey of Youth 1979 (NLSY79). The survey began in 1979 with individuals aged 14 to 21 and has since collected information on education, adult earnings, family background, ability test scores, and early academic performance.

The NLSY79 data have been widely used to study educational choices, returns to education, and their heterogeneity. For example, \citet{heckman2018returns}, \citet{brand2010benefits}, and \citet{cheng2021heterogeneous} use this dataset or closely related samples. \citet{deuber2023estimation} further study the effect of college education on the extreme upper tail of the wage distribution and find positive extremal QTE estimates. In contrast to their analysis of the unconditional extremal QTE, we condition on individual characteristics and examine whether the effect on extreme wages varies across individuals.

The outcome \(Y\) is the hourly wage at age 30, measured in dollars. The treatment variable \(D\) indicates whether an individual received a college education. In particular, \(D=1\) if the individual received any college education, and \(D=0\) if the individual completed high school but did not attend college.

Our main conditioning variable is an index of ninth grade academic performance. We construct the index as the simple average of the GPAs in four ninth grade core subjects:
\[
Z_{\mathrm{GPA}}
=
\frac{1}{4}
\left(
\mathrm{GPA}_{\mathrm{language}}
+
\mathrm{GPA}_{\mathrm{math}}
+
\mathrm{GPA}_{\mathrm{science}}
+
\mathrm{GPA}_{\mathrm{social\ science}}
\right).
\]
This variable summarizes academic performance before college attendance and allows us to examine whether the effect of college education on extreme wages varies with earlier academic achievement.

For propensity score estimation, we follow the covariate specification used by \citet{heckman2018returns} and \citet{deuber2023estimation}. The covariates \(X\) include race, region of residence in 1979, urban status in 1979, broken home status, age in 1979, parental education, number of siblings, family income in 1979, six ASVAB test scores, and GPAs from four ninth grade core subjects. There are 19 covariates in total. These variables describe family background, cognitive ability, and early academic performance, and are used to control for observed confounding between college education and adult wages.

After excluding observations with missing wages or covariates, the final sample contains \(n=805\) individuals, of whom 432 received a college education and 373 did not. Given the moderate sample size relative to the number of covariates, we estimate the propensity score using a logistic regression with first order terms only. The same estimated propensity scores are used for both the unconditional EQTE and conditional ECQTE analyses.

We focus on the target extremal quantile level
\(\tau_n^\prime=0.99\). We evaluate the ECQTE between the 0.1 and 0.9 quantiles of the ninth grade GPA index.
For local kernel estimation, we use the Gaussian kernel \(K_i(z)
=
\phi\left(\frac{Z_i-z}{h}\right)\), where \(\phi(\cdot)\) is the standard normal density. The bandwidth is \(h=\widehat{\sigma}_Z n^{-0.10}\), where \(\widehat{\sigma}_Z\) is the sample standard deviation of the conditioning variable.

Based on the simulation results, the causal Hill estimator tends to perform better than the generalized Hill estimator when the intermediate order \(k\) is small. We therefore use the causal Hill extrapolation estimator \(\widehat\delta_{\mathrm H}\) in the empirical application. For comparison, we also estimate the unconditional EQTE using the causal Hill extrapolation method of \citet{deuber2023estimation}. The unconditional and conditional estimates use the same propensity scores and the same intermediate order, \(k=40\). The unconditional EQTE provides a benchmark for the conditional estimates.

\begin{figure}[ht]
	\centering
	\includegraphics[width=0.95\textwidth]
	{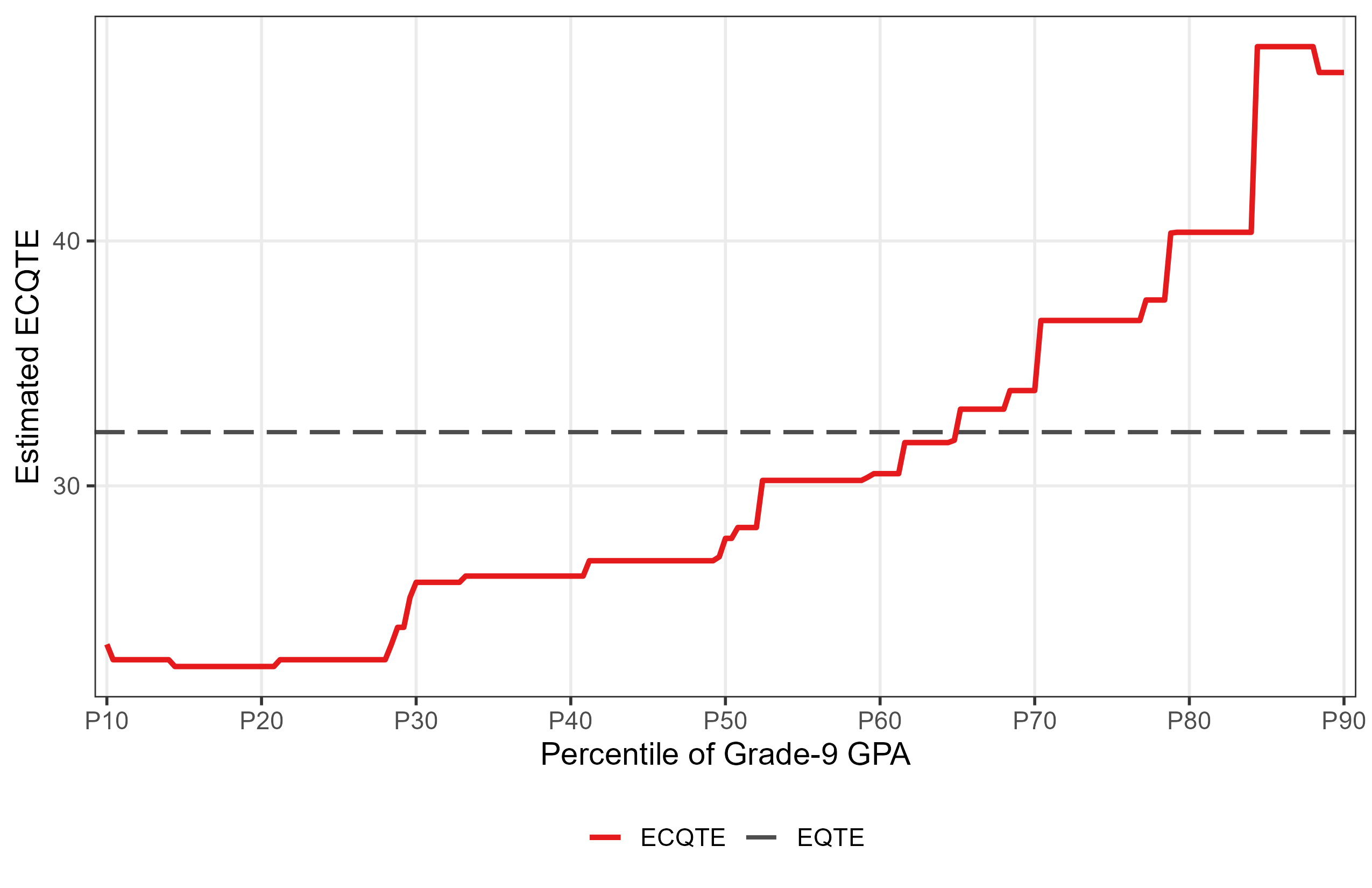}
	\caption{
		Estimated ECQTE at the 0.99 quantile over percentiles of the ninth grade GPA index.
	}
	\label{fig:real_gpa_main}
\end{figure}

Figure~\ref{fig:real_gpa_main} presents the estimated ECQTE over percentiles of the ninth grade GPA index, together with the unconditional EQTE benchmark.
Figure~\ref{fig:real_gpa_main} shows a clear pattern of heterogeneity across the distribution of ninth grade academic performance. The estimated ECQTE is positive over the entire range, but its magnitude changes substantially with the GPA index. At the lower and middle GPA percentiles, the estimated conditional effect is generally below the unconditional EQTE benchmark. The ECQTE increases as the GPA percentile becomes higher and rises sharply in the upper part of the GPA distribution. At the highest GPA percentiles, the conditional estimate is well above the unconditional benchmark.

This pattern suggests that the effect of college education on the extreme upper tail of wages is larger for individuals with stronger ninth grade academic performance. The unconditional EQTE summarizes the effect by a single number and therefore masks heterogeneity. In particular, it tends to lie above the conditional estimates for individuals with relatively low GPA and below the conditional estimates for individuals with high GPA. This illustrates the additional information provided by the conditional extremal treatment effect.

The estimated curve is step shaped in some regions, consistent with local weighted quantile estimation in a moderate sample. At a high intermediate quantile, relatively few observations determine the local estimate, which may remain at the same observed wage over nearby conditioning points before changing.

\section{Conclusion}

%This paper studies the extreme conditional quantile treatment effect (ECQTE), which characterizes heterogeneity in extremal treatment effects across observed characteristics. We propose two extrapolation procedures that combine inverse probability weighting, kernel localization, and extreme value methods. The first uses a generalized Hill estimator constructed from local intermediate conditional quantiles, while the second uses a causal Hill estimator based on marginal tail observations. We establish the asymptotic properties of both procedures and show that they exhibit different tradeoffs between first order variance and second order tail approximation.

%Monte Carlo experiments illustrate the finite sample performance of the proposed estimators and highlight their sensitivity to the intermediate order. An application to college education and wages shows substantial variation in the estimated extreme conditional quantile effect across ninth grade academic performance.

%Several extensions are of interest. The current framework imposes a common extreme value index across conditioning values within each treatment state. Allowing the extreme value index itself to vary with observed characteristics would provide a more flexible description of conditional tail heterogeneity. Data driven selection of the intermediate order and bandwidth, as well as uniform inference over the conditioning variable, are also useful directions for future research.

This paper introduces the extreme conditional quantile treatment effect (ECQTE), a
causal measure designed to characterize treatment effect heterogeneity in the
extreme tail of the outcome distribution while allowing the effect to vary with
observed characteristics. The ECQTE brings together two dimensions of treatment effect heterogeneity that are typically studied separately: heterogeneity across the outcome distribution and heterogeneity across values of observed characteristics. 
This distinction is particularly important when treatment effects vary substantially with observed characteristics and are of particular interest in the extreme tail.

We develop an extrapolation framework that combines inverse propensity weighting, kernel localization, and extreme value methods to address confounding,
covariate localization, and tail sparsity simultaneously. We propose two extrapolation procedures based on different sources of tail
information: a generalized Hill procedure using local intermediate conditional
quantiles and a causal Hill procedure using marginal tail observations. We establish the asymptotic properties of both procedures and characterize the tradeoff between their first order asymptotic variances and sufficient rate restrictions on the intermediate order.

Monte Carlo experiments illustrate the finite sample performance of the proposed estimators and highlight the importance of extrapolation for more extreme target quantiles. An application to college education and wages shows substantial variation in the estimated extreme conditional quantile effect across ninth grade academic performance.

Several extensions are of interest. The current framework assumes a common extreme value index across values of the conditioning variable within each treatment state.  Allowing the extreme value index itself to vary with observed characteristics would provide a more flexible description of conditional tail heterogeneity. Data driven selection of the intermediate order and bandwidth, as well as uniform inference over the conditioning variable, are also useful directions for future research.

\section*{Supplementary Materials}

The supplement contains the proofs of all theoretical results, the bias and variance decomposition for the main simulations, and sensitivity analyses for alternative sample sizes, conditioning points, and bandwidths.

%\clearpage
\bibliographystyle{apalike}
\bibliography{mybib}

\end{document}